\documentclass[
 reprint,
 amsmath,
 amssymb,
 aps,
 superscriptaddress,
 longbibliography
]{revtex4-2}
\usepackage{CJKutf8}

\usepackage[pdftex]{graphicx}
\graphicspath{{Fig/}}
\usepackage{wasysym}
\usepackage{amsfonts}
\usepackage{amsthm}
\usepackage{ifsym}
\usepackage{dcolumn}
\usepackage{bm}
\usepackage[normalem]{ulem}
\usepackage{mathtools}
\usepackage{booktabs}
\usepackage{placeins}
\usepackage{xcolor}
\usepackage{hyperref}
\hypersetup{
    colorlinks=true,       
    linkcolor=blue,          
    citecolor=magenta,        
    filecolor=red,      
    urlcolor=cyan           
}

\newcommand{\rmT}{\mathrm{T}}
\newcommand{\rmQ}{\mathrm{Q}}
\newcommand{\rmD}{\mathrm{D}}
\newcommand{\cA}{\mathcal{A}}
\newcommand{\cO}{\mathcal{O}}
\newcommand{\tQ}{\widetilde{\rmQ}}
\newcommand{\bT}{\mathbf{T}}

\begin{document}
\begin{CJK*}{UTF8}{gbsn}

\title{Polynomial Q-System for the Periodic XYZ Spin Chain of Any Length}

\author{De-liang Zhong (钟德亮)}
\affiliation{Institute of Theoretical Physics, Chinese Academy of Sciences, Beijing 100190, China}
\affiliation{School of Physical Sciences, University of Chinese Academy of Sciences, No. 19A Yuquan Road, Beijing 100049, China}

\date[]{} 

\begin{abstract}
We formulate the $\mathrm{Q}$-system for the periodic spin-$1/2$ XYZ chain of any length $L$ as $L-1$ polynomial equations in $L-1$ unknowns with coefficients rational in the couplings. On an elliptic curve or its double cover, we derive these equations from one Wronskian condition, obtaining energies and momenta without theta functions and recovering the XXZ and XXX limits. For generic couplings, we count solutions algebraically, outline completeness of the transfer-matrix spectrum, and check energies up to $L=20$. At elliptic roots of unity, we propose supplemented QQ relations to recover missing solutions.
\end{abstract}

\maketitle
\end{CJK*}

\section{Introduction}
\label{sec:intro}

The energy levels of a finite spin-$1/2$ XYZ chain are algebraic functions 
of its couplings $J_x,J_y,J_z$. The characteristic polynomial of the Hamiltonian makes this dependence explicit, but its degree grows as $2^L$ 
with the chain length $L$, making the computation impractical at large size. The Bethe ansatz replaces direct diagonalization by a system of coupled equations for $O(L)$ variables called Bethe roots~\cite{Bethe:1931hc,Baxter:1982zz}. However, solving these equations directly remains challenging due to the presence of both unphysical solutions and physical singular solutions~\cite{Hao:2013jqa,Nepomechie:2013mua}. 

A major step beyond the Bethe equations is Baxter's TQ relation~\cite{Baxter:1972hz,Baxter:1982zz}. Packing the Bethe roots
into the zeros of an auxiliary function $\rmQ(u)$ converts the nonlinear Bethe equations into a second-order linear difference equation relating $\rmQ(u)$ to the transfer-matrix eigenvalue $\rmT(u)$, which handles physical singular solutions smoothly without solving for individual roots. Requiring $\rmT(u)$ and $\rmQ(u)$ to be analytic, however, still admits unphysical solutions~\cite{Granet:2019knz}. 

In the isotropic XXX chain, the $\rmQ$-system~\cite{Pronko:1998xa,Kazakov:2007fy,Mukhin:2007zza,Marboe:2016yyn,Bajnok:2019zub} closes this gap by requiring a second, linearly independent polynomial solution $\tQ(u)$ to the same TQ relation and eliminating $\rmT(u)$  through a Wronskian condition. The resulting polynomial equations capture the complete spectrum~\cite{Mukhin:2007zza,Chernyak:2020lgw}. For the periodic XYZ chain with generic couplings, three difficulties obstruct the construction of a polynomial 
$\rmQ$-system~\cite{Baxter:1972hz,Baxter:1972pc,Baxter:1982zz,Baxter:2001sx}.
First, standard constructions use theta functions on a torus whose modular and shift parameters depend implicitly on $J_x:J_y:J_z$, obscuring the algebraic dependence on the couplings. Second, the absence of $\mathrm{U}(1)$ spin conservation prevents us from fixing the polynomial degrees as in the XXX chain, leaving the space of admissible 
$\tQ$ unclear even when $\rmQ$ is known. Third, at generic couplings, the usual torus quasi-periodicities require $L/2$ zeros~\cite{Baxter:1972pc,Takhtajan:1979iv,Bazhanov:2006ag}, excluding the use of the same theta-function ansatz for odd $L$.

In this Letter, we give a unified geometric construction of the periodic XYZ $\rmQ$-system at any length $L$. Mapping the torus of the spectral parameter $u$ to a cubic elliptic curve fixed by the couplings turns shifts of $u$ into rational point addition. Even lengths live on this curve, while odd lengths live on its double cover. A single Wronskian condition yields $L-1$ polynomial QQ equations in $L-1$ unknowns with coefficients rational in $J_x,J_y,J_z$, which determine momentum, energy, and normalized $\rmT(u)$ without theta functions and recover the XXZ and XXX limits. Polynomiality further enables symbolic elimination directly in terms of $J_x,J_y,J_z$, as well as numerical homotopy solving. For generic couplings, we find $2^{L-2}$ solutions per spin-flip sector at even $L$ and $2^{L-1}$ at odd $L$, counted with multiplicity. We outline how these solutions reproduce the full transfer-matrix spectrum, with one spin-flip doublet per solution at odd $L$. Agreement with the spectrum is verified by exact finite-field checks for $3\le L\le14$ and numerical homotopy checks of the energies up to $L=20$, reaching $2^{18}$ solutions per sector at representative couplings. At elliptic roots of unity, we propose supplemented QQ relations to recover missing solutions.

At even $L$ and generic anisotropy, a recent work constructed an elliptic $\rmQ$-system in a theta-function basis using spin-$1$ fusion analyticity and, under stated analytic assumptions, showed equivalence to a Wronskian condition~\cite{Jiang:2026zbo}. In our curve construction, we first fix the form of $\rmQ$
and $\tQ$. We then determine both simultaneously from $L-1$
polynomial equations over $\mathbb{Q}(J_x,J_y,J_z)$,
without evaluating theta functions or imposing a separate
fusion condition. All six $\rmQ$-functions of the minimal
$\rmQ$-system can be reconstructed from this single pair. At odd $L$, earlier approaches either added an inhomogeneous source term to the TQ relation~\cite{Cao:2013gug} or introduced generic site inhomogeneities via separation of variables~\cite{Niccoli:2012mq,Levy-Bencheton:2015mia,Niccoli:2015}. To keep the unmodified homogeneous TQ relation instead, earlier work introduced doubled-period solutions~\cite{Fabricius:2004at,Bazhanov:2006ag}. Our double cover turns that construction into one polynomial encoding both $\rmQ$ and $\tQ$, reducing odd length to $L-1$ quadratic equations rational in $J_x,J_y,J_z$.

This Letter is organized as follows. Section~\ref{sec:xxx} reviews Baxter's TQ relation and its Wronskian formulation. Section~\ref{sec:curve} constructs the polynomial QQ equations, Sec.~\ref{sec:spectrum} outlines the completeness proof, and Sec.~\ref{sec:roots} proposes supplemented QQ relations at elliptic roots of unity. We conclude in Sec.~\ref{sec:conclusion}. Conventions and technical details are given in the Supplemental Material.

\section{From Baxter's TQ relation to the Q-system}
\label{sec:xxx}

We consider the periodic spin-$1/2$ XYZ chain of length $L$ with Hamiltonian
\begin{equation}
\mathbf{H}=\frac14\sum_{j=1}^{L}
\left(
J_x\bm{\sigma}_j^x\bm{\sigma}_{j+1}^x
+J_y\bm{\sigma}_j^y\bm{\sigma}_{j+1}^y
+J_z\bm{\sigma}_j^z\bm{\sigma}_{j+1}^z
\right),
\label{eq:H}
\end{equation}
where $\bm{\sigma}_j^a$ for $a=x,y,z$ are the Pauli matrices at site $j$.

The transfer matrices $\bT(u)$ commute for all $u$. Expanding $\log\bT(u)$ at the shift point $u_{\mathrm s}$ gives the momentum and Hamiltonian as in Sec.~\ref{sm:dictionary} of the Supplemental Material. Each $\bT(u)$ also commutes with the global spin flips
\begin{equation}
 \mathbf F_z=\prod_{j=1}^{L}\bm{\sigma}_j^z,\ \
 \mathbf F_x=\prod_{j=1}^{L}\bm{\sigma}_j^x,\ \
 \mathbf F_x\mathbf F_z=(-1)^L\mathbf F_z\mathbf F_x.
 \label{eq:flips}
\end{equation}
At even $L$ the eigenvalues $\mathrm f_z,\mathrm f_x=\pm1$ label four sectors. At odd $L$, $\mathbf F_x$ reverses $\mathrm f_z$ while preserving the transfer eigenvalue $\rmT(u)$, pairing states into doublets.

Baxter~\cite{Baxter:1972hz,Baxter:1972pc,Baxter:1982zz} parametrizes $J_x:J_y:J_z$ by the crossing parameter $\eta$ and the modulus $\tau$ of the torus with periods $\pi,\pi\tau$ and $\mathrm{Im}\,\tau>0$. The parameter $\gamma$ sets the overall scale. The TQ relation reads
\begin{equation}
 \rmT(u)\,\rmQ(u)
 =f(u-\eta)\,\rmQ(u+2\eta)+f(u+\eta)\,\rmQ(u-2\eta),
 \label{eq:TQ}
\end{equation}
where $f(u)=\vartheta(u)^L$ and $\vartheta(u)=\theta_4(u|q)$,
with $q=e^{i\pi\tau}$.
The function $\vartheta(u)$ obeys $\vartheta(u+\pi)=\vartheta(u)$ and
$\vartheta(u+\pi\tau)=-q^{-1}e^{-2iu}\vartheta(u)$, with a single
simple zero on the torus at $u_0=\pi\tau/2$, in terms of which the
shift point is $u_{\mathrm s}=\eta-u_0$. For entire $\rmT,\rmQ$, evaluating~\eqref{eq:TQ} at simple zeros of $\rmQ$ gives the Bethe equations.

Given a second solution $\tQ$ as in XXX and XXZ~\cite{Pronko:1998xa,Mukhin:2007zza,Bajnok:2019zub}, define the discrete Wronskian
$W_a(u)=\tQ(u+a)\rmQ(u-a)-\tQ(u-a)\rmQ(u+a)$. Eliminating $\rmT$ between the two TQ relations gives
\begin{equation}
 \frac{W_\eta(u+2\eta)}{f(u+2\eta)}
 =\frac{W_\eta(u)}{f(u)}.
 \label{eq:W-periodicity}
\end{equation}
For the isotropic XXX chain $J_x=J_y=J_z=J$, rescaling gives $f(u)=u^L$ and $\eta=i/2$. In a multiplet whose highest-weight state has $M\le L/2$ down spins, $\rmQ$ and $\tQ$ can be chosen as polynomials of degrees $M$ and $L-M+1$~\cite{Pronko:1998xa,Mukhin:2007zza}. By~\eqref{eq:W-periodicity}, $W_{i/2}(u)/u^L$ is rational and $i$-periodic, hence constant. Normalizing $\tQ$ gives~\cite{Pronko:1998xa,Marboe:2016yyn}
\begin{equation}
 W_{i/2}(u)=u^L.
 \label{eq:QQxxx}
\end{equation}
Comparing powers of $u$ gives equations for the coefficients of $\rmQ$ and $\tQ$. To recover $\rmT$, use the determinant identity
\begin{equation*}
 W_{2\eta}(u)G(u)=W_\eta(u-\eta)G(u+2\eta)+W_\eta(u+\eta)G(u-2\eta)
\end{equation*}
for $G=\rmQ$ or $\tQ$. With~\eqref{eq:QQxxx} this gives $\rmT=W_i$.

For the XYZ chain, we follow the same strategy and search for two entire functions $\rmQ$ and $\tQ$ satisfying~\cite{Bazhanov:2006ag}
\begin{equation}
 W_\eta(u)=w\,f(u),\qquad w\ne0,
 \label{eq:QQ}
\end{equation}
where $w$ is constant. Both functions then solve~\eqref{eq:TQ} with
\begin{equation}
 \rmT(u)=\frac{W_{2\eta}(u)}{w}.
 \label{eq:Tw}
\end{equation}

\section{Polynomial Wronskian equations on the curve}
\label{sec:curve}

Since $\rmQ(u)$ and $\tQ(u)$ are entire, their Wronskian $W_\eta(u)$ is entire and $W_\eta(u)/f(u)$ is meromorphic.
As we show below for both even and odd $L$, $W_\eta(u)$ and $f(u)$ transform the same way under $u\mapsto u+\pi$ and $u\mapsto u+\pi\tau$, so their ratio is doubly periodic.
A doubly periodic meromorphic function is constant if and only if it has no poles.

Since $f=\vartheta^L$, the only possible pole is at $u_0$, of order at most $L$.
Its residue vanishes because the sum of residues on the torus is zero.
Thus constancy in~\eqref{eq:QQ} amounts to setting the $L-1$ coefficients of $(u-u_0)^{-2},\ldots,(u-u_0)^{-L}$ to zero.

To express these conditions algebraically, we map $u$ to $p(u)=(X(u),Y(u))$ on the elliptic curve~\cite{Baxter:1982zz}
\begin{equation}
 Y^2=F(X),\quad
 F(X)=(X+J_x^2)(X+J_y^2)(X+J_z^2),
 \label{eq:curve}
\end{equation}
for pairwise distinct, nonzero $J_x^2,J_y^2,J_z^2$.
Here $u_0$ maps to the point at infinity $\cO$, where $X$ and $Y$ have their only poles, of orders two and three, respectively.

The pole orders $2r$ and $2r+3$ of $X^r$ and $YX^r$ cover each order from two to $L$ exactly once.
Subtracting suitable multiples of these monomials from $W_\eta/f$ in descending order leaves a constant.
Hence, up to normalization,
\begin{equation}
 \frac{W_\eta(u)}{f(u)}\propto\mathcal{W}(X,Y)
 =\sum_{0\le2r\le L}w_rX^r
 +Y\sum_{3\le2r+3\le L}v_rX^r\, .
 \label{eq:curve-polynomial}
\end{equation}
The $L-1$ QQ equations set all nonconstant coefficients in~\eqref{eq:curve-polynomial} to zero.

The shifts in $W_\eta$ become rational point addition on~\eqref{eq:curve}, with identity $\cO$ and inverse $\ominus(X,Y)=(X,-Y)$.
For $p_i=(X_i,Y_i)$ with $p_1\ne\ominus p_2$, the sum $p_1\oplus p_2=(X_3,Y_3)$ is given by
\begin{equation}
 X_3=\lambda^2-(J_x^2+J_y^2+J_z^2)-X_1-X_2,\ \
 Y_3=\lambda(X_1-X_3)-Y_1,
 \label{eq:add}
\end{equation}
where $\lambda=(Y_2-Y_1)/(X_2-X_1)$ for $X_1\ne X_2$ and
$\lambda=F'(X_1)/(2Y_1)$ for $p_1=p_2$.
Shifting $u$ by $\pm\eta$ amounts to adding or subtracting a fixed
point $\cA$ on the curve,
\begin{equation}
 p(u+\eta)=p(u)\oplus\cA,\quad p(u-\eta)=p(u)\ominus\cA,
 \label{eq:chord}
\end{equation}
where, with $s_1=J_x+J_y+J_z$, $s_2=J_xJ_y+J_yJ_z+J_zJ_x$, and
$s_3=J_xJ_yJ_z$,
\begin{equation}
 \cA=(s_2,\Pi),\quad
 \Pi=(J_x+J_y)(J_y+J_z)(J_z+J_x).
 \label{eq:A}
\end{equation}
For later convenience, we introduce the notation $p(u+m\eta)=p(u)\oplus[m]\cA$, where $[m]\cA$ denotes the $m$-fold sum of $\cA$. For any function $g$ on the curve, we write $g_\pm=g(p(u\pm\eta))$.

To extract the energy and higher conserved charges, we need derivatives with respect to $u$, which become algebraic on~\eqref{eq:curve}.
Since $Y(u)=-\frac{\gamma}{2}\frac{dX}{du}$, the chain rule gives
\begin{equation}
 \rmD=-\gamma\frac{d}{du}
   =2Y\frac{\partial}{\partial X}
    +F'(X)\frac{\partial}{\partial Y}.
 \label{eq:curve-D}
\end{equation}

We now verify the double periodicity of $W_\eta/f$ separately for even and odd $L$.

\subsection{Even length}
\label{sec:even}

For even $L=2n$, Baxter found an entire solution $\rmQ(u)$ in each sector $\mathrm f_z,\mathrm f_x=\pm1$ satisfying $\rmQ(u+\pi)=\epsilon_z\rmQ(u)$ and $\rmQ(u+\pi\tau)=\epsilon_x(-q^{-1}e^{-2iu})^n\rmQ(u)$, with $\epsilon_{z,x}=(-1)^n\mathrm f_{z,x}$~\cite{Baxter:1972pc,Baxter:1982zz}.

In the $\epsilon_z=\epsilon_x=1$ sector, $\rmQ/\vartheta^n$ is doubly periodic with its only possible pole at $\cO$, of order at most $n$.
By~\eqref{eq:curve-polynomial} it is a polynomial $P(X,Y)$ with $n$ coefficients.
Requiring $\tQ$ to transform as $\rmQ$ already fails at $L=2$, where both polynomials would be constant and $W_\eta=0$.

The Wronskian allows more freedom. With $R=\tQ/\rmQ$,
\begin{equation*}
 \frac{W_\eta(u)}{f(u)}
 =\frac{\rmQ(u+\eta)\rmQ(u-\eta)}{f(u)}
 \bigl[R(u+\eta)-R(u-\eta)\bigr].
\end{equation*}
The first factor is doubly periodic.
The difference is also doubly periodic if $R$ changes by a constant under each period.
A linear combination of $u$~\cite{Bazhanov:2006ag} and $\rmQ'/\rmQ$ can reproduce both constants, since $\rmQ'/\rmQ$ is $\pi$-periodic and changes by $-2in$ under $u\mapsto u+\pi\tau$.
For suitable $\alpha,\beta$, the entire remainder $\tQ-\alpha u\,\rmQ-\beta\rmQ'$ therefore transforms like $\rmQ$.
Hence, with a second polynomial $\widetilde P$ of the same form as $P$,
\begin{equation}
 \rmQ=\vartheta^n P,\qquad
 \tQ=\alpha u\,\rmQ+\beta\rmQ'+\vartheta^n\widetilde{P}.
 \label{eq:partner}
\end{equation}

Substituting~\eqref{eq:partner} into $W_\eta/f$ gives
\begin{equation}
\begin{aligned}
 \mathcal W={}&(X-s_2)^{n}\Bigl(
 U\,P_+P_- + \widetilde{P}_+P_- - \widetilde{P}_-P_+\\
 &+V\Bigl[(\rmD P)_+P_- - P_+(\rmD P)_- -\frac{2n\Pi}{X-s_2}\,P_+P_-\Bigr]\Bigr)\, .
\end{aligned}
\label{eq:curve-even}
\end{equation}
The constants $U,V$ replace $\alpha,\beta$; see Sec.~\ref{sm:forms}.
Together with the $n$ coefficients of each polynomial they give $2n+2$ parameters.
Two rescalings and the shift $\tQ\to\tQ+c\,\rmQ$ generically leave $2n+2-3=L-1$ independent unknowns.
The $L-1$ equations from~\eqref{eq:curve-polynomial} have coefficients rational in $J_x,J_y,J_z$.

For $P(\cA)P(\ominus\cA)\ne0$, evaluating~\eqref{eq:Tw} and its derivative at $u_{\mathrm s}$ gives
\begin{equation}\label{eq:curve-E}
\begin{aligned}
    e^{i \mathrm{P}} & =(-1)^n\frac{P(\cA)}{P(\ominus\cA)}, \\
    \mathrm{E} &=-\frac{L}{4}\,s_1
 +\frac12\left[\frac{\rmD P}{P}(\cA)-\frac{\rmD P}{P}(\ominus\cA)\right].
\end{aligned}
\end{equation}
If $P$ vanishes at both points, \eqref{eq:curve-even} remains regular.
The momentum and energy then follow from~\eqref{eq:Tw} and its derivative at $u_{\mathrm s}$; see Sec.~\ref{sm:energy}.

For $L=4$, $P$ and $\widetilde P$ have degree at most one in $X$.
A constant $P$ gives no solution, so we rescale $\rmQ$ and shift $\tQ$ to obtain
\begin{equation*}
 P=X+c_0,\qquad \widetilde P=\tilde c_0.
\end{equation*}
The $Y$ and $X^2$ coefficients in~\eqref{eq:curve-even} give $\tilde c_0=0$ and
\begin{equation*}
 (c_0+s_2)[U(c_0+s_2)+4\Pi V]=0.
\end{equation*}
If $V=0$, $\mathcal W$ is zero or proportional to $X$. We can therefore rescale $\tQ$ to set $V=1$.

For $c_0\ne-s_2$, \eqref{eq:curve-E} gives $\mathrm P=0$ and $\mathrm E=2\Pi/(c_0+s_2)-s_1$. Eliminating $U,c_0$ from the $X^2$ and $X$ coefficients gives
\begin{equation*}
 \mathrm E^3-(J_x^2+J_y^2+J_z^2)\mathrm E+2s_3=0.
\end{equation*}
For $c_0=-s_2$, we have $P=X-s_2$, which vanishes at both $\cA$ and
$\ominus\cA$. Setting the $X$ coefficient of $\mathcal W$ to zero gives
$U=-2s_1$ and $\mathcal W=8\Pi^2s_3\ne0$, while the $u\to u_{\mathrm s}$
limit gives $\mathrm P=\pi$ and $\mathrm E=0$. Together with the three
roots above, this recovers all four eigenstates in this sector.

In the sectors $(\epsilon_z,\epsilon_x)=(-,+),(-,-),(+,-)$, the signs of $h_a=\sqrt{X+J_a^2}$ with $a=x,y,z$, respectively, cancel those of $\rmQ/\vartheta^n$.
Thus $P=h_a\rmQ/\vartheta^n$ is doubly periodic, vanishes at $(-J_a^2,0)$ and has pole order at most $n+1$ at $\cO$.
Repeating the same argument gives curve polynomials $P(X,Y)$ and $\widetilde P(X,Y)$ with $n$ free coefficients each; see Secs.~\ref{sm:forms} and~\ref{sm:energy} of the Supplemental Material.

At $L=8$, we can see how the second solution $\tQ$ removes unphysical
solutions to the TQ relation. The $12$-dimensional block of~\eqref{eq:H} in the sector $\mathrm f_z=\mathrm f_x=1$ with $\mathrm P=0$ has determinant $8(J_xJ_yJ_z)^4\ne0$, so there is no zero-energy state. However, $P=(X-s_2)^2$ gives an entire $\rmT(u)$ through~\eqref{eq:TQ} with $\mathrm P=\mathrm E=0$~\cite{Jiang:2026zbo}. Our QQ relation excludes this solution since no choice of $\widetilde P,U,V$ in~\eqref{eq:curve-even} gives a nonzero constant $\mathcal W$.

Finally, our solution $\rmQ, \tQ$ directly generates the even-length minimal $\rmQ$-system~\cite{Jiang:2026zbo}; see Sec.~\ref{sm:minimal}.

\subsection{Odd length}
\label{sec:odd}

For $L=2n+1$, shifting~\eqref{eq:TQ} by $u\mapsto u+\pi\tau$
constructs $\tQ(u)$ directly from
$\rmQ(u)$~\cite{Fabricius:2004at,Bazhanov:2006ag},
\begin{equation}
 \tQ(u)=q^{L/2}e^{iLu}\rmQ(u+\pi\tau),
 \label{eq:Qtilde}
\end{equation}
with $\rmQ(u)$ defined on the \textit{doubled torus} of periods $\pi$ and $2\pi\tau$ by $\rmQ(u+\pi)=i\,\rmQ(u)$ and
$\rmQ(u+2\pi\tau)=q^{-2L}e^{-2iLu}\rmQ(u)$~\cite{Fabricius:2002bi,Fabricius:2004at,Bazhanov:2006ag}.
Since $\tQ(u+\pi)=-i\,\tQ(u)$, the two solutions are linearly independent and $W_\eta$ is $\pi$-periodic.
Under $u\mapsto u+\pi\tau$, $\rmQ$ and $\tQ$ exchange up to the common factor $q^{-L/2}e^{-iLu}$.
The exchange reverses the sign of the determinant, so $W_\eta$ and $f$ both acquire the factor $-q^{-L}e^{-2iLu}$.
Thus $W_\eta/f$ is doubly periodic.

The points $u$ and $u+\pi\tau$ have the same $(X,Y)$.
To distinguish the two sheets, we introduce two more coordinates, $Z\propto h_z$ and $S=\rmD Z$.
Both change sign under $u\mapsto u+\pi\tau$.
Thus $Z$ alone suffices except at $X=-J_z^2$, where it has a simple zero on each sheet.
There $S$ takes the opposite nonzero values $\pm(J_y^2-J_z^2)$.
With $\mu=(J_y^2-J_z^2)/(J_x^2-J_z^2)$, the two coordinates satisfy
\begin{equation}
\begin{aligned}
 Z^{2}&=\mu\,(X+J_z^{2}), &  ZS & =\mu\,Y,\\
 S^{2}&=\mu\,(X+J_x^{2})(X+J_y^{2}). & &
\end{aligned}
\label{eq:curve-cover}
\end{equation}

On the doubled torus, $\vartheta^{n+1}$ has $2(n+1)=L+1$ zeros, one more than $\rmQ$.
To supply the extra zero, set $\mathsf h(u)=e^{-iu/2}\theta_4(u+u_*\,|\,q^2)$ with $u_*=(\pi-\pi\tau)/2$.
It has a simple zero at $u_*$ and multipliers $-i$ and $q^{-2}e^{-2iu}$ under shifts by $\pi$ and $2\pi\tau$, respectively.
Thus $P=\mathsf h\,\rmQ/\vartheta^{n+1}$ is doubly periodic with poles of order at most $n+1$ only at $u_0$ and $u_0+\pi\tau$.

The pole orders of $X,Y,Z,S$ are $2,3,1,2$, respectively.
Thus $P$ is a linear combination of $n+1$ monomials $X^r,YX^r$ even under sheet exchange and $n+1$ odd monomials $ZX^r,SX^r$.
The condition $P(u_*)=0$ at $(X,Y,Z,S)=(-J_z^2,0,0,J_y^2-J_z^2)$ leaves $L$ free coefficients.
By~\eqref{eq:Qtilde}, the second solution uses the same polynomial on the opposite sheet,
\begin{equation}
 \widetilde P(X,Y,Z,S)=P(X,Y,-Z,-S),
 \label{eq:odd}
\end{equation}
with no new unknowns. Substitution into $W_\eta/f$ gives
\begin{equation}
\begin{aligned}
 \mathcal W={}&\frac{(X-s_2)^{n+1}}{\sigma(X-X_z)}
 \Bigl[(Z+Z_0)P_+\widetilde P_- -(Z-Z_0)P_-\widetilde P_+\Bigr],
\end{aligned}
\label{eq:curve-odd}
\end{equation}
where $X_z=2J_xJ_y-s_2$, $\sigma^2=(J_x+J_z)(J_y+J_z)$, and
$Z_0=-\sigma(J_y-J_z)/(J_x+J_z)$; see Secs.~\ref{sm:dictionary} and~\ref{sm:forms} of the Supplemental Material.

The factor $X-X_z$ cancels because $P(u_*)=0$.
Both sheet exchange and $\sigma\mapsto-\sigma$ leave~\eqref{eq:curve-odd} invariant.
The latter sends $Z_0$ to $-Z_0$ and exchanges $P_\pm$ with $\widetilde P_\pm$ by~\eqref{eq:sm-lift}.
Thus~\eqref{eq:curve-odd} reduces to~\eqref{eq:curve-polynomial}, giving $L-1$ homogeneous quadratic equations in the coefficients of $P$ over $\mathbb{Q}(J_x,J_y,J_z)$.

For $L=3$ and $s_2\ne0$, the condition $P(u_*)=0$ gives
$P=c_0(X+J_z^2)+c_1Z+c_2(S-J_y^2+J_z^2)$.
Since $c_2=0$ gives no solution, we set $c_2=1$.
The $Y$ coefficient in~\eqref{eq:curve-odd} gives
$c_1[(J_x+J_z)c_0-(J_y-J_z)]=0$.

For $c_1=0$, setting the $X$ coefficient to zero gives
\begin{equation*}
 c_0=\frac{\sigma^2-(J_x+J_y)^2\pm(J_x+J_y)\sqrt{s_1^2-3s_2}}{J_x^2-J_z^2}.
\end{equation*}
This pair gives $\mathrm P=0$ and
$\mathrm E=s_1/4\mp\sqrt{s_1^2-3s_2}/2$; see Sec.~\ref{sm:energy} of the Supplemental Material.

For $c_1\ne0$, the $Y$ coefficient fixes $c_0=(J_y-J_z)/(J_x+J_z)$
and the $X$ coefficient gives $c_1=\pm i\sqrt3(J_x+J_y)$.
This pair gives $\mathrm P=\pm2\pi/3$ and $\mathrm E=-s_1/4$,
recovering all four doublets.

\section{Completeness away from elliptic roots of unity}
\label{sec:spectrum}

We outline the proof of completeness for generic couplings.
For odd $L$, \eqref{eq:curve-odd} gives $L-1$ homogeneous
quadratic equations for the $L$ coefficients of $P$. Since the
overall normalization of $P$ is arbitrary, we need only determine
$L-1$ independent coefficient ratios. For even $L=2n$, let
$a_i,b_i$ be the coefficients of $P,\widetilde P$. The combinations
$b_ia_j-b_ja_i$, $Ua_ia_j$ and $Va_ia_j$ are unchanged under
$\tQ\to\tQ+c\,\rmQ$ and scale by a common factor under independent
rescalings of $\rmQ$ and $\tQ$. The QQ equations are linear in
these projective coordinates, which parametrize a variety of
dimension $L-1$ and degree $4^{n-1}=2^{L-2}$.

To apply B\'ezout's theorem~\cite{Cox:2005}, we must show that
the projective solutions are isolated. It suffices to exclude
$w_0=0$ in~\eqref{eq:curve-polynomial}. Since $w_0$ is homogeneous
of positive degree, it must vanish somewhere on any
positive-dimensional projective family of solutions.

If $w_0=0$, then $W_\eta\equiv0$ and $R=\tQ/\rmQ$ has period $2\eta$.
For generic couplings, a pole of $R$ would require infinitely many
distinct zeros of $\rmQ$ on the doubled torus, but $\rmQ$ has only
finitely many. Hence $R$ is entire. Since $R'$ has periods $2\pi$ and
$2\pi\tau$, it is constant. Thus $R$ is linear in $u$, and its period
$2\eta$ makes it constant. At odd $L$ this contradicts the linear
independence of $\rmQ$ and $\tQ$, while at even $L$ all projective
coordinates vanish. Thus $w_0\ne0$ and~\eqref{eq:Tw} gives an entire
$\rmT(u)$. B\'ezout's theorem gives $2^{L-1}$ solutions at odd $L$ and
$2^{L-2}$ per sector at even $L$, counted with multiplicity.

To show that the resulting functions $\rmT(u)$ reproduce the full
spectrum of $\bT(u)$, we introduce inhomogeneities $\xi_j$ at each site,
with $\sum_{j=1}^L\xi_j=0$. This gives $\bT_\xi(u)$ and replaces $f(u)$
in~\eqref{eq:TQ} and~\eqref{eq:QQ} by $f_\xi(u)=\prod_{j=1}^L\vartheta(u-\xi_j)$. For generic inhomogeneities $\xi_j$, the solutions vary analytically with $\xi_j$ and give distinct entire functions $\rmT(u)$ via~\eqref{eq:Tw}. At odd $L$, each such $\rmT(u)$ satisfies the functional conditions to be an eigenvalue of $\bT_\xi(u)$~\cite{Niccoli:2015}, with one doublet per solution.

At even $L$, fix a sector $(\mathrm f_z,\mathrm f_x)$ and
generic inhomogeneities $\xi_j$. We use the vector TQ
relation~\cite{Slavnov:2020xxj} to obtain $\rmQ$ for one
eigenvalue of $\bT_\xi(u)$ and solve $W_\eta=f_\xi$ for
an entire $\tQ$. We show that for one such solution,
$\det[\rmT(u)\mathbf 1-\bT_\xi(u)]=0$ in this sector
for all $u$, and that this identity continues to hold
under sufficiently small variations
$\xi_j\mapsto\xi_j+\delta\xi_j$ with $\sum_j\delta\xi_j=0$.

We now connect this solution to any other solution for
the original $\xi_j$ in the same sector. As we vary
$(P,\widetilde P,U,V)$ between the two solutions, the
zeros of $W_\eta$ determine the inhomogeneities along
the path. Since the determinant vanishes near the starting
point, it vanishes along the entire path by analytic
continuation.

At both endpoints $W_\eta\propto f_\xi$, so the two sets
of zeros $u_0+\xi_j$ are identical on the torus. After
relabelling, each $\xi_j$ can differ from its original value
by an integer combination of the periods $\pi$ and $\pi\tau$.
These changes add up to zero since $\sum_j\xi_j=0$ at both
endpoints. Permutations and such shifts preserve the spectrum
of $\bT_\xi/f_\xi$ in this sector. Since
$\rmT/f_\xi=W_{2\eta}/W_\eta$, the other solution also gives
an eigenvalue of the original $\bT_\xi(u)$ in this sector.

Taking $\xi_j\to0$ in the characteristic polynomial recovers the homogeneous spectrum with the correct multiplicities. A detailed proof will be given elsewhere.

Exact finite-field checks for $3\le L\le14$ and numerical homotopy checks for $15\le L\le20$ confirm complete agreement with the spectrum of~\eqref{eq:H}. See Sec.~\ref{sm:checks} of the Supplemental Material.

\section{Elliptic roots of unity}
\label{sec:roots}

An elliptic root of unity occurs when the point $\cA$ has
finite order $\ell\ge3$, so that
$\ell\eta=\pi(m+n\tau)$ with integers $m,n$.
By a modular transformation, we can always bring $\eta$
to the real axis, $\eta=\pi j/\ell$ with $j,\ell$ coprime.
With the corresponding rescaling of $\gamma$, this merely
permutes the couplings in~\eqref{eq:sm-J}, leaving
$s_1,s_2,s_3$, the elliptic curve~\eqref{eq:curve} and
the point $\cA$ unchanged.

At these elliptic roots of unity~\cite{Baxter:2001sx,Fabricius:2002bi,Fabricius:2004at,Roan:2006rq,Cao:2013gug}, as in the XXZ chain~\cite{Hou:2023jkr}, the relations~\eqref{eq:curve-even} and~\eqref{eq:curve-odd} can miss states where $W_\eta\equiv0$. Whenever $[L-2M]\cA=\cO$ for $0\le M<L/2$, the TQ relation~\eqref{eq:TQ} admits solutions $\rmQ_M$ with $M$ zeros on the torus satisfying
$\rmQ_M(u+\pi)=\pm i^L\rmQ_M(u)$~\cite{Baxter:2001sx,Fabricius:2002bi,Fabricius:2004at,Hagendorf:2011ps}.

To construct a second solution with $W_\eta\ne0$, set
$R=\tQ_M/\rmQ_M$. Evaluating the Wronskian~\eqref{eq:QQ} at $u+\eta$ gives
\begin{equation*}
 R(u+2\eta)-R(u)=\frac{w f(u+\eta)}{\rmQ_M(u)\rmQ_M(u+2\eta)}
 \equiv\Phi(u).
\end{equation*}
Since $f(u)$ and $\rmQ_M(u)\rmQ_M(u+2\eta)$ are $2\pi$-periodic,
$\Phi(u+2\ell\eta)=\Phi(u+2\pi j)=\Phi(u)$. Summing over $\ell$
steps of $2\eta$ gives
\begin{equation*}
 R(u+2\pi j)-R(u)
 =\sum_{k=0}^{\ell-1}\Phi(u+2k\eta)
 \equiv\ell\,\frac{C(u)}{\rmQ_M(u)}.
\end{equation*}
Shifting $u$ by $2\eta$ cyclically permutes the $\ell$ terms, so
$C/\rmQ_M$ has period $2\eta$. Subtracting $\frac{u}{2\eta}C/\rmQ_M$
from $R$ cancels this change over $2\pi j=2\ell\eta$ and leaves a
$2\pi j$-periodic remainder $B/\rmQ_M$, giving
\begin{equation}
 \tQ_M(u)=B(u)+\frac{u}{2\eta}C(u).
 \label{eq:root}
\end{equation}
Since $[L-2M]\cA=\cO$, each summand transforms as $f/\rmQ_M^2$ under both periods.
Hence $C$ transforms as $f/\rmQ_M$.
We propose the same law for $B$ and require both functions to be entire.
With $G_\pm=G(u\pm\eta)$, the $2\eta$-periodicity of $C/\rmQ_M$ and~\eqref{eq:QQ} give
\begin{equation}
\begin{aligned}
 C_+\rmQ_{M,-}-C_-\rmQ_{M,+}&=0,\\
 B_+\rmQ_{M,-}-B_-\rmQ_{M,+}+C_+\rmQ_{M,-}&=w\,f.
\end{aligned}
\label{eq:root-QQ}
\end{equation}

At $\eta=\pi/3$ and $(J_x,J_y,J_z)=(6,3,-2)$, we verified
that~\eqref{eq:curve-odd} and~\eqref{eq:root-QQ} together recover all distinct
transfer-matrix eigenvalues for $L=3,5,7,9$.
For $L=3$, \eqref{eq:root-QQ} recovers the three missing doublets. See Sec.~\ref{sm:roots} of the Supplemental Material.

\section{Discussion and outlook}
\label{sec:conclusion}

The main lesson of our construction is that choosing the right geometry and coordinates makes the algebraic structure of the XYZ $\rmQ$-system emerge automatically. Rational dependence on $J_x,J_y,J_z$, polynomial Wronskian equations without special functions or separate fusion filtering, and projective solution counting without $\mathrm{U}(1)$ spin conservation all follow directly. This geometric approach clarifies the long-standing challenges of odd lengths and elliptic roots of unity in the periodic XYZ chain, and unifies XYZ with the XXZ and XXX $\rmQ$-systems through the equal-coupling limits of the curve; see Sec.~\ref{sm:equal} of the Supplemental Material.

Our framework opens several directions. At elliptic roots of unity, lifting the supplemented QQ relations~\eqref{eq:root-QQ} to closed curve polynomials and proving completeness with multiplicities remain open. Extending the curve construction to accommodate other boundary conditions is a natural next step. Since the polynomial $\rmQ$-system is rational in the couplings, computational algebraic geometry may also extend algebraic torus partition-function methods~\cite{LykkeJacobsen:2018nhn} to the eight-vertex model and provide access to eigenstates and physical observables beyond the spectrum. Extending this geometric construction to higher-rank elliptic models~\cite{Krichever:1996qd} is another interesting direction. More broadly, we hope that related algebraic-geometric structures will shed light on integrable systems in the gauge-gravity duality~\cite{Beisert:2010jr}, including elliptic Bethe equations in
supersymmetric gauge theories~\cite{Benini:2018mlo,Benini:2018ywd,Eghrari:2026hhq,DeMarco:2026wud} and
the quantum spectral curves of planar $\mathcal{N}=4$ super-Yang-Mills
theory~\cite{Gromov:2013pga}, ABJM theory~\cite{Cavaglia:2014exa}, and
$\mathrm{AdS}_3/\mathrm{CFT}_2$~\cite{Cavaglia:2021eqr,Ekhammar:2021pys}.

\bibliography{refs}

\clearpage
\setcounter{secnumdepth}{3}
\setcounter{section}{0}\setcounter{equation}{0}\setcounter{table}{0}\setcounter{figure}{0}
\renewcommand{\thesection}{S\arabic{section}}
\renewcommand{\theequation}{S\arabic{equation}}
\renewcommand{\thetable}{S\arabic{table}}
\renewcommand{\thefigure}{S\arabic{figure}}
\renewcommand{\theHsection}{S\arabic{section}}
\renewcommand{\theHsubsection}{\theHsection.\Alph{subsection}}
\renewcommand{\theHequation}{S\arabic{equation}}
\renewcommand{\theHtable}{S\arabic{table}}
\renewcommand{\theHfigure}{S\arabic{figure}}
\onecolumngrid

\centerline{\large\bfseries Supplemental Material}

\section{Conventions and the elliptic curve}\label{sm:dictionary}

\paragraph{Jacobi theta functions.}

For a torus with coordinate $u$ and periods $\pi$ and $\pi\tau$, with $\mathrm{Im}\,\tau>0$,
we define $q=e^{i\pi\tau}$ and the four Jacobi theta functions $\theta_j(u)\equiv\theta_j(u|q)$ by
\begin{equation*}
 \theta_1(u)=\sum_{m\in\mathbb Z+1/2}q^{m^2}e^{im(2u-\pi)},\quad
 \theta_2(u)=\sum_{m\in\mathbb Z+1/2}q^{m^2}e^{2imu},\quad
 \theta_3(u)=\sum_{m\in\mathbb Z}q^{m^2}e^{2imu},\quad
 \theta_4(u)=\sum_{m\in\mathbb Z}(-1)^m q^{m^2}e^{2imu}.
\end{equation*}
We set $\vartheta(u)=\theta_4(u)$.

\paragraph{XYZ coupling parametrization.}

Baxter~\cite{Baxter:1972pc,Baxter:1982zz} parametrizes the couplings $J_x,J_y,J_z$ in~\eqref{eq:H} as
\begin{equation}
 J_x=\gamma\,\frac{\theta_1'(0)\,\theta_4(2\eta)}{\theta_1(2\eta)\,\theta_4(0)},\qquad
 J_y=\gamma\,\frac{\theta_1'(0)\,\theta_3(2\eta)}{\theta_1(2\eta)\,\theta_3(0)},\qquad
 J_z=\gamma\,\frac{\theta_1'(0)\,\theta_2(2\eta)}{\theta_1(2\eta)\,\theta_2(0)},
 \label{eq:sm-J}
\end{equation}
where $\gamma\ne0$ and $2\eta\notin\pi\mathbb Z+\pi\tau\mathbb Z$.
Set $s_1=J_x+J_y+J_z$ and $s_2=J_xJ_y+J_yJ_z+J_zJ_x$.
We use three special points on the torus, namely the zero $u_0=\pi\tau/2$ of $\vartheta$, the shift point $u_{\mathrm s}=\eta-u_0$, and the zero $u_*=\pi/2-u_0$ of the double-cover function $\mathsf h$ used in Sec.~\ref{sec:odd}.

\paragraph{Integrability.}

Baxter's eight-vertex $R$ matrix~\cite{Baxter:1972hz,Bazhanov:2006ag} is
\begin{equation}
 \mathbf R(u)=\frac{\theta_1(2\eta)}{2}\left[
 \frac{\theta_1(u)}{\theta_1(\eta)}\,\mathbf 1\otimes\mathbf 1
 +\frac{\theta_4(u)}{\theta_4(\eta)}\,\bm{\sigma}^x\otimes\bm{\sigma}^x
 +\frac{\theta_3(u)}{\theta_3(\eta)}\,\bm{\sigma}^y\otimes\bm{\sigma}^y
 +\frac{\theta_2(u)}{\theta_2(\eta)}\,\bm{\sigma}^z\otimes\bm{\sigma}^z
 \right].
 \label{eq:sm-R}
\end{equation}
The periodic transfer matrix is
\begin{equation}
 \bT(u)=\bigl(-iq^{-1/4}e^{i(u+u_0)}\bigr)^L\,
 \mathrm{tr}_0\!\left[\mathbf R_{01}(u+u_0)\cdots\mathbf R_{0L}(u+u_0)\right],
 \label{eq:sm-T}
\end{equation}
where $0$ labels the auxiliary space and the prefactor gives $\bT(u)$ the same quasi-periodicity as $f(u)$ in~\eqref{eq:TQ}. Since $\mathbf R(\eta)$ is proportional to the permutation operator, $\bT(u_{\mathrm s})$ is proportional to the shift operator $e^{-i\mathbf P}$.
For the total momentum $\mathbf P$ and Hamiltonian $\mathbf H$ we obtain
\begin{gather}
 e^{i\mathbf P}|\chi_1\ldots\chi_L\rangle
 =|\chi_L\chi_1\ldots\chi_{L-1}\rangle,\qquad
 e^{i\mathbf P}=e^{-iL\eta}f(u_{\mathrm s}+\eta)\,\bT(u_{\mathrm s})^{-1},
 \label{eq:sm-shift}\\
 \mathbf H=\frac{\gamma}{2}
 \left.\frac{d}{du}\log\frac{\bT(u)}{f(u)}\right|_{u=u_{\mathrm s}}
 +\frac{Ls_1}{4}\,\mathbf 1.
 \label{eq:sm-H}
\end{gather}

\paragraph{Map to the elliptic curve.}

Define
\begin{equation*}
 h_x(u)=\gamma\,\frac{\theta_1'(0)\,\theta_4(u-u_0)}{\theta_1(u-u_0)\,\theta_4(0)},\qquad
 h_y(u)=\gamma\,\frac{\theta_1'(0)\,\theta_3(u-u_0)}{\theta_1(u-u_0)\,\theta_3(0)},\qquad
 h_z(u)=\gamma\,\frac{\theta_1'(0)\,\theta_2(u-u_0)}{\theta_1(u-u_0)\,\theta_2(0)}.
\end{equation*}
The map to the elliptic curve~\eqref{eq:curve} reads
\begin{equation}
 p(u)=(X,Y),\qquad
 X=h_x^2-J_x^2=h_y^2-J_y^2=h_z^2-J_z^2,\qquad
 Y=h_xh_yh_z.
 \label{eq:sm-map}
\end{equation}

\paragraph{Double cover.}

For odd $L$, the doubled torus with periods $\pi$ and $2\pi\tau$ parametrizes the double cover~\eqref{eq:curve-cover} via
\begin{equation}
 Z=-\frac{\theta_4(0)^2}{\theta_3(0)^2}\,h_z,\qquad
 S=\rmD Z=-\frac{\theta_4(0)^2}{\theta_3(0)^2}\,h_xh_y,\qquad
 \mu=\frac{\theta_4(0)^4}{\theta_3(0)^4},\qquad
 \sigma=-h_z(u_0+\eta),
 \label{eq:sm-cover}
\end{equation}
where $\mu$ and $\sigma$ agree with $\mu=(J_y^2-J_z^2)/(J_x^2-J_z^2)$ and $\sigma^2=(J_x+J_z)(J_y+J_z)$ in~\eqref{eq:curve-cover} and~\eqref{eq:curve-odd}. Shifting $u\mapsto u+\pi\tau$ sends $(X,Y,Z,S)\mapsto(X,Y,-Z,-S)$, and at $u_*$ we have $Z=0$ and $S=J_y^2-J_z^2$. Under $u\mapsto u\pm\eta$, the shifted coordinates $X_\pm,Y_\pm$ are determined by~\eqref{eq:add} and~\eqref{eq:chord}, while the other two coordinates and $\rmD S$ are given by
\begin{equation}
 Z_\pm=\sigma\,\frac{(J_x+J_y)Z\mp S}{X-s_2},\qquad
 S_\pm=\rmD Z_\pm,\qquad
 \rmD S=Z(2X+J_x^2+J_y^2).
 \label{eq:sm-lift}
\end{equation}

\section{Derivation of the polynomial QQ relations, momentum, and energy}
\label{sm:derivation}

\subsection{Evaluation of the Wronskian}
\label{sm:forms}

\subsubsection{Even length, $(\epsilon_z,\epsilon_x)=(+,+)$}

For $L=2n$, differentiate $\rmQ=\vartheta^nP$ using~\eqref{eq:curve-D}. Substitution into~\eqref{eq:partner} gives
\begin{equation*}
 \rmQ'(u)=\vartheta(u)^n\left[n\frac{\vartheta'(u)}{\vartheta(u)}P-\frac{\rmD P}{\gamma}\right],\qquad
 \tQ(u)=\vartheta(u)^n\left[\widetilde P+
 \left(\alpha u+n\beta\frac{\vartheta'(u)}{\vartheta(u)}\right)P
 -\frac{\beta}{\gamma}\rmD P\right].
\end{equation*}
Evaluating at $u\pm\eta$ and expanding the Wronskian gives
\begin{equation*}
\begin{aligned}
 \frac{W_\eta(u)}{[\vartheta(u+\eta)\vartheta(u-\eta)]^n}
 ={}&\widetilde P_+P_--\widetilde P_-P_+
 -\frac{\beta}{\gamma}\bigl[(\rmD P)_+P_--P_+(\rmD P)_-\bigr]\\
 &+\left[2\eta\alpha+n\beta\left(\frac{\vartheta'(u+\eta)}{\vartheta(u+\eta)}
 -\frac{\vartheta'(u-\eta)}{\vartheta(u-\eta)}\right)\right]P_+P_-.
\end{aligned}
\end{equation*}
The two theta-function combinations can be simplified using
\begin{align}
 \frac{\vartheta(u+\eta)\vartheta(u-\eta)}{\vartheta(u)^2}
 &=-\frac{\theta_1(\eta)^2}{\gamma^2\theta_1'(0)^2}(X-s_2),
 \label{eq:sm-prod}\\
 \frac{\vartheta'(u+\eta)}{\vartheta(u+\eta)}-\frac{\vartheta'(u-\eta)}{\vartheta(u-\eta)}
 &=2\frac{\theta_1'(\eta)}{\theta_1(\eta)}+\frac{2\Pi}{\gamma(X-s_2)}.
 \label{eq:sm-diff}
\end{align}
The left-hand side of~\eqref{eq:sm-prod} is doubly periodic with simple zeros at $u_0\pm\eta$ and a double pole at $u_0$, so it is proportional to $X-s_2$, and expanding as $u\to u_0$ via~\eqref{eq:sm-map} fixes the prefactor.
Similarly, the left-hand side of~\eqref{eq:sm-diff} is doubly periodic with simple poles of residues $\mp 1$ at $u_0\pm\eta$, matching $2\Pi/[\gamma(X-s_2)]$, and the limit $u\to u_0$ fixes the constant term.
Multiplying by $[\vartheta(u+\eta)\vartheta(u-\eta)/\vartheta(u)^2]^n$ and substituting~\eqref{eq:sm-prod} and~\eqref{eq:sm-diff} into $W_\eta/f$ gives~\eqref{eq:curve-even} with
\begin{equation}
 U=2\eta\alpha+2n\beta\,\frac{\theta_1'(\eta)}{\theta_1(\eta)},\qquad
 V=-\frac{\beta}{\gamma},\qquad
 \frac{W_\eta}{f}=\left[-\frac{\theta_1(\eta)^2}{\gamma^2\theta_1'(0)^2}\right]^n\mathcal W(X,Y).
 \label{eq:sm-UV}
\end{equation}

\subsubsection{The other three sectors}

In each sector, we choose $h_a = \sqrt{X + J_a^2}$ to match the sign changes of $\rmQ/\vartheta^n$ under shifts by $\pi$ and $\pi\tau$:
\begin{equation*}
 \begin{array}{l@{\quad}ccc}
 \toprule
 (\epsilon_z,\epsilon_x)&(-,+)&(-,-)&(+,-)\\
 \midrule
 h_a&h_x&h_y&h_z\\
 (J_a,J_b,J_c)&(J_x,J_y,J_z)&(J_y,J_z,J_x)&(J_z,J_x,J_y)\\
 \bottomrule
 \end{array}
\end{equation*}
Then $P=h_a\rmQ/\vartheta^n$ is doubly periodic. Since $\tQ-\alpha u\,\rmQ-\beta\rmQ'$ transforms in the same way as $\rmQ$, \eqref{eq:partner} becomes
\begin{equation}
 \rmQ=\frac{\vartheta^n}{h_a}P,\qquad
 \tQ=\alpha u\,\rmQ+\beta\rmQ'+\frac{\vartheta^n}{h_a}\widetilde P.
 \label{eq:sm-axis-ansatz}
\end{equation}
Since $h_a$ has a simple zero at $(-J_a^2,0)$ and a simple pole at $\cO$, both $P$ and $\widetilde P$ vanish at $(-J_a^2,0)$ and have pole order at most $n+1$ at $\cO$. Using~\eqref{eq:sm-map}, \eqref{eq:add}, and~\eqref{eq:chord},
we obtain
\begin{equation*}
 \frac{1}{h_a(u+\eta)h_a(u-\eta)}
 =-\frac{1}{s_2+J_a^2}\,\frac{X-s_2}{X+s_2-2J_bJ_c}.
\end{equation*}
The constant factor $-1/(s_2+J_a^2)$ multiplies the normalization in~\eqref{eq:sm-UV}, while the remaining ratio modifies the prefactor in~\eqref{eq:curve-even}. Differentiating $1/h_a$ gives an additional contribution to the $V$ term through
\begin{equation*}
 \frac{\rmD h_a}{h_a}=\frac{Y}{X+J_a^2},\qquad
 \left(\frac{\rmD h_a}{h_a}\right)_+-\left(\frac{\rmD h_a}{h_a}\right)_-
 =\frac{2\Pi}{X-s_2}+\frac{2(J_b+J_c)(X+J_a^2)}{X+s_2-2J_bJ_c}.
\end{equation*}
With $U,V$ defined as in~\eqref{eq:sm-UV}, we obtain
\begin{equation}
\begin{aligned}
 \mathcal W(X,Y)=\frac{(X-s_2)^{n+1}}{X+s_2-2J_bJ_c}\Biggl(&
 U P_+P_-+\widetilde P_+P_--\widetilde P_-P_+\\
 &+V\left[(\rmD P)_+P_--P_+(\rmD P)_-
 -2\left(\frac{(n+1)\Pi}{X-s_2}+\frac{(J_b+J_c)(X+J_a^2)}{X+s_2-2J_bJ_c}\right)P_+P_-\right]\Biggr).
\end{aligned}
 \label{eq:sm-axis}
\end{equation}
Because $P$ and $\widetilde P$ vanish at $(-J_a^2,0)$, all finite poles in~\eqref{eq:sm-axis} cancel, leaving an $L$-coefficient curve polynomial~\eqref{eq:curve-polynomial}.

\subsubsection{Odd length, $L=2n+1$}

Using~\eqref{eq:Qtilde}, \eqref{eq:odd}, and the
quasi-periodicity of $\vartheta$ gives
\begin{equation*}
 \rmQ(u)=\frac{\vartheta(u)^{n+1}}{\mathsf h(u)}P,\qquad
 \tQ(u)=(-1)^{n+1}\frac{\vartheta(u)^{n+1}}{q^{1/2}e^{iu}\mathsf h(u+\pi\tau)}\,\widetilde P.
\end{equation*}
The $\mathsf h$ factors obey the shifted identity
\begin{equation}
 \frac{q^{1/2}e^{i(u\mp\eta)}\mathsf h(u\pm\eta)\mathsf h(u\mp\eta+\pi\tau)}{\vartheta(u)}
 =C_0\,(Z\mp Z_0).
 \label{eq:sm-odd-products}
\end{equation}
The proof is simple: for the upper signs, the left-hand side is elliptic on the doubled torus, with simple poles at $u_0$ and $u_0+\pi\tau$ and zeros at $u_*-\eta$ and $u_*+\eta+\pi\tau$. By~\eqref{eq:sm-cover} and~\eqref{eq:sm-lift}, $Z-Z_0$ has the same poles and zeros, so their ratio is a nonzero constant $C_0$. Shifting $u$ by $\pi\tau$ gives the lower signs with the same $C_0$.

Substituting~\eqref{eq:sm-prod} and~\eqref{eq:sm-odd-products} into the Wronskian gives
\begin{equation*}
 \frac{W_\eta}{f}=-\frac{1}{C_0}\left[\frac{\theta_1(\eta)}{\gamma\theta_1'(0)}\right]^{2n+2}
 (X-s_2)^{n+1}\left[\frac{P_+\widetilde P_-}{Z-Z_0}-\frac{P_-\widetilde P_+}{Z+Z_0}\right].
\end{equation*}
Since $P(u_*)=0$, $P_+$ vanishes at $u_*-\eta$ and $\widetilde P_-$ at $u_*+\eta+\pi\tau$. This cancels
both zeros of $Z-Z_0$. Exchanging the sheets gives the cancellation for $Z+Z_0$.
Combining the fractions using $Z^2-Z_0^2=\mu(X-X_z)$ gives~\eqref{eq:curve-odd}
up to an overall constant.

\subsection{Momentum and energy}
\label{sm:energy}

For both even and odd $L$, the momentum and energy follow from~\eqref{eq:sm-shift} and~\eqref{eq:sm-H}
by evaluating the Wronskian in~\eqref{eq:Tw} and its first derivative at $u_{\mathrm s}$.
This prescription also applies to singular solutions, since $\rmT(u_{\mathrm s})\ne0$
and no division by either $\rmQ$-function is required.

Since $\vartheta$ has a simple zero at $-u_0$, $W_\eta(u-\eta)=wf(u-\eta)$
vanishes to order $L$ at $u_{\mathrm s}=\eta-u_0$.
For $\rmQ(u_{\mathrm s})\ne0$, the determinant identity before~\eqref{eq:QQ} and~\eqref{eq:sm-shift}
give
\begin{equation*}
\begin{aligned}
 \rmT(u)&=\frac{W_{2\eta}(u)}{w}
 =f(u+\eta)\frac{\rmQ(u-2\eta)}{\rmQ(u)}
 +O\bigl((u-u_{\mathrm s})^L\bigr),\\
 e^{i\mathrm P}&=e^{-iL\eta}\frac{f(u_{\mathrm s}+\eta)}{\rmT(u_{\mathrm s})}
 =e^{-iL\eta}\frac{\rmQ(u_{\mathrm s})}{\rmQ(u_{\mathrm s}-2\eta)}.
\end{aligned}
\end{equation*}
Since $p(-u_0)=\cO$, \eqref{eq:chord} gives $p(u_{\mathrm s})=\cA$ and $p(u_{\mathrm s}-2\eta)=\ominus\cA$.

\subsubsection{Even length, $L=2n$}

In the $(+,+)$ sector, $\rmQ=\vartheta^nP$.
Evenness and quasi-periodicity of $\vartheta$ give
\begin{equation*}
 \vartheta(-u-u_0)=\vartheta(u+u_0)=-e^{-2iu}\vartheta(u-u_0),\qquad
 e^{i\mathrm P}=e^{-2in\eta}
 \left[\frac{\vartheta(\eta-u_0)}{\vartheta(-\eta-u_0)}\right]^n
 \frac{P(\cA)}{P(\ominus\cA)}
 =(-1)^n\frac{P(\cA)}{P(\ominus\cA)}.
\end{equation*}

To compute the energy, we first evaluate the contribution of the theta functions in $\rmT/f$.
Writing
\begin{equation*}
 \frac{\vartheta(u+\eta)^2\vartheta(u-2\eta)}{\vartheta(u)^3}
 =\left[\frac{\vartheta(u+\eta)\vartheta(u-\eta)}{\vartheta(u)^2}\right]^2
 \frac{\vartheta(u)\vartheta(u-2\eta)}{\vartheta(u-\eta)^2}
\end{equation*}
and applying~\eqref{eq:sm-prod} at $u$ and $u-\eta$ gives
\begin{equation*}
 \frac{\gamma}{2}\frac{d}{du}\log
 \left[\frac{\vartheta(u+\eta)^2\vartheta(u-2\eta)}{\vartheta(u)^3}\right]^n
 =\frac{n\gamma}{2}\frac{d}{du}\log\bigl[(X(u)-s_2)^2(X(u-\eta)-s_2)\bigr].
\end{equation*}
By~\eqref{eq:curve-D}, $X'=-2Y/\gamma$ and $X''=2F'(X)/\gamma^2$.
The factorization $s_2+J_a^2=(J_a+J_b)(J_a+J_c)$ gives $F'(s_2)=2s_1\Pi$.
Expanding at $u_{\mathrm s}$, and using~\eqref{eq:sm-map} and the evenness of $X(u)$ around $u_0$ for the pole at $u_{\mathrm s}-\eta=-u_0$, we obtain
\begin{equation*}
 X(u)=s_2-\frac{2\Pi}{\gamma}(u-u_{\mathrm s})
 +\frac{2s_1\Pi}{\gamma^2}(u-u_{\mathrm s})^2+O\bigl((u-u_{\mathrm s})^3\bigr),\qquad
 X(u-\eta)=\frac{\gamma^2}{(u-u_{\mathrm s})^2}+O(1).
\end{equation*}
The double zero cancels the double pole, leaving
\begin{equation*}
 [X(u)-s_2]^2[X(u-\eta)-s_2]
 =4\Pi^2\left[1-\frac{2s_1}{\gamma}(u-u_{\mathrm s})+O\bigl((u-u_{\mathrm s})^2\bigr)\right].
\end{equation*}
Adding the constant in~\eqref{eq:sm-H} gives $-ns_1+Ls_1/4=-Ls_1/4$.
Including the logarithmic derivative of the polynomial ratio yields~\eqref{eq:curve-E}.

In the other sectors, $h_a(u_{\mathrm s}-2\eta)=-h_a(u_{\mathrm s})$ implies that $1/h_a$ reverses the sign of $e^{i\mathrm P}$, while $\rmD h_a/h_a=Y/(X+J_a^2)$ shifts the energy by $-\Pi/(s_2+J_a^2)=-(J_b+J_c)$. Thus
\begin{equation}
 e^{i\mathrm P}=(-1)^{n+1}\frac{P(\cA)}{P(\ominus\cA)},\qquad
 \mathrm E=-\frac L4s_1-(J_b+J_c)+\frac12
 \left[\frac{\rmD P}{P}(\cA)-\frac{\rmD P}{P}(\ominus\cA)\right].
 \label{eq:sm-axis-EP}
\end{equation}

\subsubsection{Singular solutions at even length}

At $u_{\mathrm s}$, $W_\eta(u_{\mathrm s}-\eta)=0$ reduces the determinant identity to $\rmT(u_{\mathrm s})\rmQ(u_{\mathrm s})=f(u_{\mathrm s}+\eta)\rmQ(u_{\mathrm s}-2\eta)$.
Since $\rmT(u_{\mathrm s})$ and $f(u_{\mathrm s}+\eta)$ are nonzero, $P(\cA)$ and $P(\ominus\cA)$ vanish together.
The function $X-s_2$ has simple zeros precisely at these two points.
If the zeros of $P$ at $\cA$ and $\ominus\cA$ are simple, we can therefore write
\begin{equation*}
 P=(X-s_2)P_{\mathrm{reg}},\qquad P_{\mathrm{reg}}(\cA)P_{\mathrm{reg}}(\ominus\cA)\ne0.
\end{equation*}
After division by $\rmQ(u)$, the term proportional to $W_\eta(u-\eta)$
still vanishes to order at least $L-1$ and does not contribute to the momentum or energy.
Since $Y$ changes sign between $\cA$ and $\ominus\cA$ while $X$ stays fixed,
the expansions of $X(u-2\eta)$ and $X(u)$ around $u_{\mathrm s}$ have opposite linear terms and the same quadratic term.
Thus the factor $X-s_2$ in $\rmQ(u-2\eta)/\rmQ(u)$ gives
\begin{equation*}
 \frac{X(u-2\eta)-s_2}{X(u)-s_2}
 =-\left[1+\frac{2s_1}{\gamma}(u-u_{\mathrm s})+O\bigl((u-u_{\mathrm s})^2\bigr)\right].
\end{equation*}
The constant term $-1$ shifts the momentum by $\pi$, and multiplying the logarithmic derivative of this ratio by $\gamma/2$ adds $s_1$ to the energy. Therefore, in the $(+,+)$ sector
\begin{equation}
 e^{i\mathrm P}=(-1)^{n+1}\frac{P_{\mathrm{reg}}(\cA)}{P_{\mathrm{reg}}(\ominus\cA)},\qquad
 \mathrm E=\left(1-\frac L4\right)s_1+\frac12
 \left[\frac{\rmD P_{\mathrm{reg}}}{P_{\mathrm{reg}}}(\cA)
 -\frac{\rmD P_{\mathrm{reg}}}{P_{\mathrm{reg}}}(\ominus\cA)\right].
 \label{eq:sm-singular-EP}
\end{equation}
In the other three sectors, $1/h_a$ again reverses the sign of $e^{i\mathrm P}$
and subtracts $J_b+J_c$ from the energy, as in~\eqref{eq:sm-axis-EP}.

\subsubsection{Odd length, $L=2n+1$}

At odd length, $P$ depends on the sheet of the double cover. To express the momentum and energy in terms of curve coordinates $(X,Y)$ alone, we use the fact that $\rmQ$ and $\tQ$ give the same transfer-matrix eigenvalue.
For $\rmQ(u_{\mathrm s})\tQ(u_{\mathrm s})\ne0$, multiplying the two expressions for $\rmT$
obtained from the determinant identity gives
\begin{equation*}
 \rmT(u)^2=f(u+\eta)^2
 \frac{\rmQ(u-2\eta)\tQ(u-2\eta)}
 {\rmQ(u)\tQ(u)}
 +O\bigl((u-u_{\mathrm s})^L\bigr).
\end{equation*}
Under the exchange of sheets, $P$ and $\widetilde P$ are
interchanged, so their product $N=P\widetilde P$ is a polynomial
in $(X,Y)$. Matching zeros at $u_*$ and $u_*+\pi\tau$ and quasi-periodicity gives
\begin{equation*}
 e^{iu}\mathsf h(u)\mathsf h(u+\pi\tau)
 \propto\vartheta(u)h_z(u),
\end{equation*}
and multiplying $\rmQ$ and $\tQ$ from Sec.~\ref{sm:forms} yields
\begin{equation*}
 \rmQ(u)\tQ(u)\propto
 \frac{\vartheta(u)^L}{h_z(u)}N(X,Y).
\end{equation*}
This has precisely the same form as the even-length ansatz~\eqref{eq:sm-axis-ansatz}
in the $(+,-)$ sector, with $n$ replaced by $L$ and $P$ by $N$.
Repeating the derivation of~\eqref{eq:sm-axis-EP} for $\rmT^2$ and $f^2$
therefore gives $e^{2i\mathrm P}$ and $2\mathrm E$.
Since $L$ is odd, $(-1)^{L+1}=1$ gives $e^{2i\mathrm P}=N(\cA)/N(\ominus\cA)$, and $e^{iL\mathrm P}=1$ uniquely selects $e^{i\mathrm P}=(e^{2i\mathrm P})^{(L+1)/2}$.
For $N(\cA)N(\ominus\cA)\ne0$, we thus obtain
\begin{equation}
 e^{i\mathrm P}=\left[\frac{N(\cA)}{N(\ominus\cA)}\right]^{(L+1)/2},\qquad
 \mathrm E=-\frac L4s_1-\frac{J_x+J_y}{2}
 +\frac14\left[\frac{\rmD N}{N}(\cA)-\frac{\rmD N}{N}(\ominus\cA)\right].
 \label{eq:sm-odd-EP}
\end{equation}

\section{From the Wronskian to the minimal Q-system}
\label{sm:minimal}

Let $G^\pm(u)=G(u\pm\eta)$, $\Delta G=G^+-G^-$, and $W_\eta[A,B]=A^+B^--A^-B^+$. The bilinear relations below follow from the Pl\"ucker identity
\begin{equation*}
 -C\,W_\eta[\Delta A,\Delta B]
 =(\Delta C)^+W_\eta[A,B]^--(\Delta C)^-W_\eta[A,B]^+,
 \qquad C\in\{A,B\}.
\end{equation*}

\paragraph{Even length, $L=2n$.}

Set $\rmQ_{0,0}=w e^{-iLu}f$, $\rmQ_{1,0}=e^{-inu}\rmQ$, and
\begin{equation*}
 \rmQ_{0,1}=-W_\eta[\Delta(e^{-inu}\tQ),\Delta(e^{-inu}\rmQ)],\qquad
 \rmQ_{0,2}=W_\eta[\Delta^2(e^{-inu}\tQ),\Delta^2(e^{-inu}\rmQ)].
\end{equation*}
The QQ relations are
\begin{equation}
\begin{aligned}
 \rmQ_{1,1}&=\Delta\rmQ_{1,0},\qquad &
 \rmQ_{1,0}\rmQ_{0,1}&=\rmQ_{1,1}^+\rmQ_{0,0}^--\rmQ_{1,1}^-\rmQ_{0,0}^+,\\
 \rmQ_{1,2}&=\Delta\rmQ_{1,1}, &
 \rmQ_{1,1}\rmQ_{0,2}&=\rmQ_{1,2}^+\rmQ_{0,1}^--\rmQ_{1,2}^-\rmQ_{0,1}^+.
\end{aligned}
 \label{eq:sm-minimal}
\end{equation}
These QQ relations agree with those in~\cite{Jiang:2026zbo}.

\paragraph{Odd length, $L=2n+1$.}

Recall that we should work on the double cover of the torus, so it is natural to introduce two $\rmQ$-systems. If we set
\begin{equation*}
 \rmQ_{0,0}=f=\vartheta^L,\qquad
 \rmQ_{0,1}=-\frac1w W_\eta[\Delta\tQ,\Delta\rmQ],\qquad
 \rmQ_{1,0}=\rmQ,\qquad
 \check{\rmQ}_{1,0}(u)=\tQ(u)=q^{L/2}e^{iLu}\rmQ(u+\pi\tau),
\end{equation*}
the QQ relations are
\begin{equation}
\begin{aligned}
 \rmQ_{1,1}&=\Delta\rmQ_{1,0},\qquad &
 \rmQ_{1,0}\rmQ_{0,1}&=\rmQ_{1,1}^+\rmQ_{0,0}^--\rmQ_{1,1}^-\rmQ_{0,0}^+,\\
 \check{\rmQ}_{1,1}&=\Delta\check{\rmQ}_{1,0}, &
 \check{\rmQ}_{1,0}\rmQ_{0,1}&=\check{\rmQ}_{1,1}^+\rmQ_{0,0}^--\check{\rmQ}_{1,1}^-\rmQ_{0,0}^+.
\end{aligned}
 \label{eq:sm-minimal-odd}
\end{equation}
Each line of~\eqref{eq:sm-minimal-odd} is a first-level QQ relation sharing $\rmQ_{0,0}$ and $\rmQ_{0,1}$.

\section{Recovering the XXZ and XXX chains}
\label{sm:equal}

The XXZ case is obtained by taking $J_x=J_y=J\ne0$ in the XYZ Hamiltonian~\eqref{eq:H}, where the total $z$-spin, or equivalently the down-spin number $M$, is conserved. Taking further $J_z=J$ leads to the XXX case and restores the full $\mathrm{SU}(2)$ symmetry.

In this limit, the elliptic curve~\eqref{eq:curve} degenerates to $Y^2=(X+J^2)^2(X+J_z^2)$, with a singular point at $(-J^2,0)$ (a node for $J_z^2\ne J^2$ and a cusp for $J_z=\pm J$).
The coordinate $t=Y/(X+J^2)$ rationalizes the curve as
\begin{equation*}
 X=t^2-J_z^2,\qquad Y=t(t^2+\rho^2),\qquad \rho^2=J^2-J_z^2,
\end{equation*}
mapping the point at infinity $\cO$ to $t=\infty$ and, for $J_z\ne -J$, $\cA$ in~\eqref{eq:A} to $t(\cA)=J+J_z$.

In the $t$ coordinate, the point-addition rule~\eqref{eq:add} simplifies to
\begin{equation*}
 t(p_1\oplus p_2)=\frac{t_1t_2-\rho^2}{t_1+t_2}\, .
\end{equation*}
Setting $t_1=t$ and $t_2=\pm t(\cA)=\pm(J+J_z)$ in~\eqref{eq:chord} yields
\begin{equation}
 t_\pm=\frac{(J+J_z)t\mp\rho^2}{J+J_z\pm t}.
 \label{eq:sm-rational-shift}
\end{equation}

\paragraph{XXZ limit ($\rho\ne0$).}

To bring the QQ relation into a more familiar form, we perform a 
further change of coordinates $t\mapsto\zeta$ that maps the two node 
branches $t=\pm i\rho$ to $\zeta=0,\infty$, and turns the shifts 
in~\eqref{eq:sm-rational-shift} into multiplicative shifts
\begin{equation*}
 \zeta=\frac{t-i\rho}{t+i\rho},\qquad
 \zeta_\pm=\mathfrak q^{\pm1}\zeta,\qquad
 \mathfrak q=\frac{J_z-i\rho}{J},\qquad
 \mathfrak q+\mathfrak q^{-1}=\frac{2J_z}{J}.
\end{equation*}
All $L$ zeros of $f$ sit at $\zeta(\cO)=1$, so symmetrically rescaling $f$ to $\zeta^{-L/2}(\zeta-1)^L$ turns~\eqref{eq:QQ} into the trigonometric Wronskian~\cite{Pronko:1998xa,Bajnok:2019zub}
\begin{equation}
 \tQ(\mathfrak q\zeta)\rmQ(\zeta/\mathfrak q)-\tQ(\zeta/\mathfrak q)\rmQ(\mathfrak q\zeta)
 =w\,(\zeta^{1/2}-\zeta^{-1/2})^L,\qquad w\ne0.
 \label{eq:sm-xxz}
\end{equation}
For a state with $M\le L/2$ down spins, only $M$ zeros of $\rmQ$ remain at finite nonzero $\zeta$. The remaining zeros move to $\zeta=0,\infty$, reducing $\rmQ$ to a degree-$M$ Laurent polynomial in $\zeta^{1/2}$.

\paragraph{XXX limit ($J_z=J$).}

At $\rho=0$, \eqref{eq:sm-rational-shift} reduces to $1/t_\pm=1/t\pm 1/(2J)$. In the coordinate $\tilde u=iJ/t$, the shifts become $\tilde u_\pm=\tilde u\pm i/2$, the point at infinity $\cO$ maps to $\tilde u=0$, and the cusp $t=0$ moves to $\tilde u=\infty$. The excess zeros of $\rmQ$ thus escape to $\tilde u=\infty$, leaving a degree-$M$ polynomial in each $\mathrm{SU}(2)$ multiplet. Identifying $\tilde u$ with the XXX spectral parameter in~\eqref{eq:QQxxx} and normalizing by $w$ recovers $W_{i/2}(u)=u^L$.

\section{Modular and numerical checks of the XYZ spectrum}
\label{sm:checks}

Away from elliptic roots of unity, we have tested whether the solutions of our polynomial QQ equations~\eqref{eq:curve-even}, \eqref{eq:sm-axis}, and~\eqref{eq:curve-odd} reproduce the spectrum of~\eqref{eq:H} with the correct energies, multiplicities, and momenta via~\eqref{eq:curve-E}, \eqref{eq:sm-axis-EP}, and~\eqref{eq:sm-odd-EP}.

\paragraph{Modular checks for $3\le L\le14$.}

Because our QQ equations, energy, and momentum formulas are purely polynomial and rational in the couplings with no special functions, for integer $J_x,J_y,J_z$ they reduce exactly over a finite field $\mathbb F_p$ with a large prime $p$. Individual eigenvalues generally do not lie in $\mathbb F_p$, so we compare characteristic polynomials in $\mathbb F_p[x]$, which encode all eigenvalues together with their multiplicities. Comparing $\mathbf H$ alone would test only energies. Since $\mathbf H$ commutes with the shift operator $e^{i\mathbf P}$ in~\eqref{eq:sm-shift}, comparing $\mathbf H+\kappa\,e^{i\mathbf P}$ for several values of $\kappa$ checks the energies, momenta, and their pairing simultaneously. We perform this comparison in each of the four spin-flip sectors for even $L$, and in the $\mathrm f_z=+1$ sector for odd $L$, which selects one representative from each degenerate doublet.

For $3\le L\le14$, we solved the reduced QQ systems over $\mathbb F_p$ with \texttt{msolve}~\cite{Berthomieu:2021} modulo the primes $1000003$ and $1000033$, at $(J_x,J_y,J_z)=(13,7,5)$, $(5,3,2)$, and $(37,13,12)$, and extracted the characteristic polynomial of $\mathrm E+\kappa\,e^{i\mathrm P}$ directly in $\mathbb F_p[x]$ from the quotient algebra of the ideal formed by QQ.
Singular states are handled using the reduction in Sec.~\ref{sm:energy}.
Across all $180$ cases, coming from $30$ length-sector instances, $3$ coupling triples, and $2$ primes, we found exact agreement modulo $p$,
\begin{equation}
 \prod_{\text{QQ solutions}}\bigl(x-\mathrm E-\kappa\,e^{i\mathrm P}\bigr)
 =\det\bigl(x\mathbf 1-\mathbf H-\kappa\,e^{i\mathbf P}\bigr),
 \qquad \kappa=0,1,2,3.
 \label{eq:sm-charpoly}
\end{equation}

\paragraph{Longer chains for $15\le L\le 20$.}

For larger chain lengths, solving the QQ system over $\mathbb F_p$ becomes computationally expensive, so we instead solve the equations numerically by homotopy continuation followed by high-precision Newton refinement.

At the representative generic couplings $(J_x,J_y,J_z)=(13,7,5)/13$, rescaled to order unity for numerical conditioning, we found all $2^{L-2}$ distinct solutions in each of the four spin-flip sectors for even $L=16,18,20$, up to $2^{18}$ per sector at $L=20$, and all $2^{L-1}$ distinct solutions for odd $L=15,17,19$, up to $2^{18}$ doublets at $L=19$.

In all these cases, the numerical QQ energies and momenta have negligible imaginary error, and within each momentum pair $\{\mathrm P,-\mathrm P\}$ the real parts of the energies match direct diagonalization of $\mathbf H$ to an error below $5.4\times10^{-14}$ of the largest absolute eigenvalue in the sector.

\section{Supplemented QQ relations at elliptic roots of unity}
\label{sm:roots}

Under the modular transformation in Sec.~\ref{sec:roots},
$u+u_0$ and $\eta$ are rescaled by the same factor.
Since $\vartheta(u)=-iq^{-1/4}e^{i(u+u_0)}\theta_1(u+u_0)$,
the modular transformation of $\theta_1$ gives
$f(u)\to e^{2\chi(u)}f(u)$, where $\chi(u)$ is a polynomial
of degree at most two. Multiplying both $\rmQ_M$ and $\tQ_M$
by $e^{\chi(u)}$ gives
\begin{equation*}
 W_\eta(u)\mapsto e^{\chi(u+\eta)+\chi(u-\eta)}W_\eta(u)
 =e^{2\chi(u)+\eta^2\chi''}W_\eta(u).
\end{equation*}
Since $\chi''$ is constant, the extra factor is absorbed
into $w$ in~\eqref{eq:QQ}. The ratio $R=\tQ_M/\rmQ_M$
and hence $\Phi(u)=R(u+2\eta)-R(u)$ remain unchanged.

In the choice of periods in Sec.~\ref{sec:roots}, the
solution $\rmQ_M$ with $M$ zeros on the torus takes the form
$\rmQ_M(u)=e^{i(L/2+r)u}\prod_{a=1}^M\theta_1(u-b_a|q)$
with $r\in\mathbb Z$.
Substituting~\eqref{eq:root} into~\eqref{eq:Tw} cancels the explicit $u$ term via the first equation of~\eqref{eq:root-QQ}, giving
\begin{equation}
 \rmT(u)=\frac{1}{w}\Bigl[B(u+2\eta)\rmQ_M(u-2\eta)-B(u-2\eta)\rmQ_M(u+2\eta)+2C(u+2\eta)\rmQ_M(u-2\eta)\Bigr].
 \label{eq:sm-root-T}
\end{equation}

\paragraph{Worked example at $L=3$.}

For $(J_x,J_y,J_z)=(6,3,-2)$ and $\eta=\pi/3$, $\cA=(0,36)$ has order three. Exact diagonalization of~\eqref{eq:H} gives one doublet at $\mathrm P=0$, $\mathrm E=21/4$ and three at $\mathrm P=0,\pm2\pi/3$ with $\mathrm E=-7/4$. The odd QQ relation~\eqref{eq:curve-odd} only produces the first doublet.

To recover the other three doublets, we first determine the momenta allowed by~\eqref{eq:root-QQ}. Since $\cA$ has order three, $3-2M$ must be divisible by three. With $0\le M<3/2$ this leaves only $M=0$, so $\rmQ_0(u)=e^{i(3/2+r)u}$ with $r\in\mathbb Z$. Since $\rmQ_0$ has no zeros, the momentum formula in Sec.~\ref{sm:energy} gives
\begin{equation*}
 e^{-i\mathrm P}=e^{3i\eta}
 \frac{\rmQ_0(u_{\mathrm s}-2\eta)}{\rmQ_0(u_{\mathrm s})}
 =e^{-2ir\eta}=e^{-2\pi ir/3}\equiv\rho.
\end{equation*}
Increasing $r$ by three leaves $\rho$ unchanged. Thus $r=0,1,2$ give the three momenta $0,2\pi/3,-2\pi/3$, respectively.

For each momentum we still have to show that $\rmQ_0$ admits an entire second solution $\tQ_0$ with $W_\eta=f$. We therefore solve~\eqref{eq:root-QQ} for $B$ and $C$ with $w=1$. These give $\tQ_0$ by~\eqref{eq:root} and $\rmT(u)$ by~\eqref{eq:sm-root-T}, from which
we extract the energy.

Since $B$ and $C$ transform like $f/\rmQ_0$, the ratios $b=B\rmQ_0/f$ and $g=C\rmQ_0/f$ are doubly periodic with at most a triple pole at $\cO$, so both are curve polynomials in $1,X,Y$. To express~\eqref{eq:root-QQ} on the curve, we need $f(u\pm\eta)/f(u)$.
For $3\eta=\pi$ these ratios are doubly periodic with a triple pole at $\cO$ and a triple zero at $\ominus\cA$ and $\cA$, respectively. The linear factors $\psi_\pm=36+7X\pm Y$ obey $\psi_+\psi_-=-X^3$ and have the same zeros and poles. Matching the nonzero values at
$\cA$ for the $+$ sign and at $\ominus\cA$ for the $-$ sign gives $f(u\pm\eta)/f(u)=-\psi_\pm/72$. Using $\rmQ_0(u\pm2\eta)=-\rho^{\mp1}\rmQ_0(u)$, we obtain
\begin{equation*}
 \psi_+(u)g_+-\rho\,\psi_-(u)g_-=0,\qquad
 \psi_+(u)(b_++g_+)-\rho\,\psi_-(u)b_-=72/\rho.
\end{equation*}

To solve these linear equations, as $\psi_\pm$ are linear in $X,Y$, we can use the basis $1,\psi_+,\psi_-$ instead of $1,X,Y$. For this choice, $2\eta=\pi-\eta$ gives
\begin{equation*}
 \psi_\pm(u)\psi_\pm(u\pm\eta)=-72\psi_\mp(u),\qquad
 \psi_\pm(u)\psi_\mp(u\pm\eta)=72^2.
\end{equation*}
With $g=g_0+g_1\psi_++g_2\psi_-$, the first equation gives
$72g_1=-\rho g_0$ and $72g_2=-\rho^{-1}g_0$. The second fixes
$g_0=-1/3$ and determines $b$ up to $b\to b+cg$, since this adds
$c$ times the first equation to the second. Thus
\begin{equation*}
 g=\frac{\rho\,\psi_++\rho^{-1}\psi_--72}{216},\qquad
 b=\frac{\rho^{-1}\psi_--\rho\,\psi_+}{216}+cg.
\end{equation*}
The triple zero of $f$ at $\cO$ cancels the poles of $b$ and $g$,
so $B=fb/\rmQ_0$ and $C=fg/\rmQ_0$ are entire for all three momenta.
After substitution into~\eqref{eq:sm-root-T}, the arbitrary constant $c$
drops out and we find
\begin{equation*}
 \frac{\rmT(u)}{f(u)}=1+3g=\frac{\rho\,\psi_++\rho^{-1}\psi_-}{72}.
\end{equation*}
In particular, for $\mathrm P=0$ we find $\rmT/f=1+7X/36$,
distinct from the first doublet with $\rmT/f=1$.

At $\cA$, $\psi_+=72$, $\rmD\psi_+=1008$ and $\psi_-=\rmD\psi_-=0$.
Thus~\eqref{eq:sm-H} gives $\mathrm E=21/4-1008/(2\cdot72)=-7/4$
for all three momenta, recovering the three missing doublets.

\end{document}